\documentclass[conference]{IEEEtran}
\usepackage[T1]{fontenc}
\usepackage{amsmath,amsthm}
\usepackage{stix2}
\usepackage{bm}
\usepackage{graphicx}
\usepackage[nocompress]{cite}
\usepackage[hidelinks]{hyperref}
\usepackage{orcidlink}
\graphicspath{{figures/}}

\allowdisplaybreaks[3]

\theoremstyle{plain}
\newtheorem{theorem}{Theorem}
\newtheorem{proposition}{Proposition}
\newtheorem{lemma}{Lemma}
\newtheorem{corollary}{Corollary}

\newcommand{\bu}{\mathbf{u}}
\newcommand{\ba}{\mathbf{a}}
\newcommand{\bb}{\mathbf{b}}
\newcommand{\bw}{\mathbf{w}}
\newcommand{\by}{\mathbf{y}}
\newcommand{\bn}{\mathbf{n}}
\newcommand{\bt}{\mathbf{t}}
\newcommand{\bg}{\mathbf{g}}
\newcommand{\bs}{\mathbf{s}}
\newcommand{\bq}{\mathbf{q}}
\newcommand{\bv}{\mathbf{v}}
\newcommand{\bz}{\mathbf{z}}
\newcommand{\bh}{\mathbf{h}}
\newcommand{\bB}{\mathbf{B}}
\newcommand{\bD}{\mathbf{D}}
\newcommand{\bE}{\mathbf{E}}
\newcommand{\bF}{\mathbf{F}}
\newcommand{\bG}{\mathbf{G}}
\newcommand{\bH}{\mathbf{H}}
\newcommand{\bI}{\mathbf{I}}
\newcommand{\bJ}{\mathbf{J}}
\newcommand{\bP}{\mathbf{P}}
\newcommand{\bR}{\mathbf{R}}
\newcommand{\bT}{\mathbf{T}}
\newcommand{\bphi}{\bm{\phi}}
\newcommand{\tA}{\tilde{\mathbf{A}}}
\renewcommand{\Re}{\operatorname{Re}}
\renewcommand{\Im}{\operatorname{Im}}
\newcommand{\tr}{\operatorname{tr}}
\newcommand{\diag}{\operatorname{diag}}
\newcommand{\sinc}{\operatorname{sinc}}
\newcommand{\Var}{\operatorname{Var}}
\newcommand{\CN}{\mathcal{CN}}
\newcommand{\Lm}{\mathcal{L}_m}
\newcommand{\OD}{\mathrm{OD}}
\newcommand{\CRB}{\mathrm{CRB}}
\newcommand{\PEB}{\mathrm{PEB}}
\newcommand{\SINR}{\mathrm{SINR}}
\newcommand{\LO}{\mathrm{LO}}
\newcommand{\dd}{\mathrm{d}}
\newcommand{\jj}{\mathrm{j}}
\newcommand{\T}{\mathsf{T}}
\newcommand{\Hm}{\mathsf{H}}

\begin{document}
\bstctlcite{IEEEexample:BSTcontrol}% IEEE style: more than six authors -> first author et al.

\title{Quantum XL-MIMO With RIS-Synthesized Local\\ Oscillators for Near-Field Range-Angle ISAC}

\author{\IEEEauthorblockN{Muhammad Shoaib Ayub\,\orcidlink{0000-0002-6566-8832}\textsuperscript{\dag\ddag},
Rausley Adriano Amaral de Souza\,\orcidlink{0000-0002-6179-9894}\textsuperscript{\ddag}, \textit{Senior Member, IEEE},\\
Dem\'{o}stenes Zegarra Rodr\'{\i}guez\,\orcidlink{0000-0001-5401-7551}\textsuperscript{\S}, \textit{Senior Member, IEEE},
Felipe Augusto Pereira de Figueiredo\,\orcidlink{0000-0002-2167-7286}\textsuperscript{$\ast$\ddag}}
\IEEEauthorblockA{School of Electrical Engineering, University of Ulsan, Ulsan, South Korea\textsuperscript{\dag}\\
National Institute of Telecommunications (INATEL), Santa Rita do Sapuca\'{\i}, MG, Brazil\textsuperscript{\ddag}\\
Federal University of Lavras (UFLA), Lavras, MG, Brazil\textsuperscript{\S}\\
Email: felipe.figueiredo@inatel.br\textsuperscript{$\ast$}}}

\maketitle

\begin{abstract}
Rydberg atomic receivers detect microwave fields optically and are emerging as compact wireless front ends. This paper shows that the spatial profile of the local oscillator (LO) in a segmented vapor-cell aperture with one optical readout per cell acts as a continuous receive beamformer applied before photodetection. A feed-illuminated reconfigurable intelligent surface (RIS) can synthesize this profile and thereby enable an aperture read by only a few photodetectors to focus in range and angle like an extremely large-scale MIMO array. We derive an LO-defined signal model with finite optical depth and a mirror-source law that maps any focal point to the RIS phases. A Fresnel-kernel closed form of the cell response yields the depth of focus and the irrecoverable defocusing loss of a planar LO. Closed-form Cram\'er-Rao bounds prove that range is identifiable only with at least three cells and that per-cell readout retains the fraction $(1-1/M^2)(1-4/M^2)$ of the range information of a fully digital aperture. For integrated sensing and communication, we minimize the position-error bound under user SINR constraints by an augmented Lagrangian method with closed-form gradients. For a six-cell, 0.7-m aperture at 28~GHz, the RIS-synthesized LO focuses within 0.05~dB of the ideal gain, reduces the root range bound 3.4-fold at 2~m relative to a planar LO, and attains a position error of 58.8~mm at a 15-dB SINR target, 4.4 times lower than with the best cell partition.
\end{abstract}

\begin{IEEEkeywords}
Rydberg atomic receiver, local oscillator, XL-MIMO, near-field ISAC, reconfigurable intelligent surface, Cram\'er-Rao bound.
\end{IEEEkeywords}

% =====================================================================
\section{Introduction}
% =====================================================================
Rydberg atomic quantum receivers (RAQRs) measure radio-frequency fields through highly excited alkali atoms and require no metallic antenna~\cite{sedlacek2012,holloway2014}. In the superheterodyne configuration, a strong local oscillator (LO) dresses a Rydberg transition, the weak signal beats with it, and the beat note is read out optically through electromagnetically induced transparency (EIT)~\cite{jing2020,fleischhauer2005}. The wireless performance of RAQRs~\cite{gong2026raqr} and of multi-cell atomic MIMO receivers~\cite{cui2025atomicmimo} has recently been characterized.

Extremely large-scale MIMO (XL-MIMO) places users and targets within the Rayleigh distance $2D^2/\lambda$ of an aperture of length $D$, where the spherical wavefront enables focusing in range as well as in angle~\cite{cui2023nf,lu2022xl}. This property benefits near-field localization~\cite{guerra2021} and integrated sensing and communication (ISAC)~\cite{liu2022isac,wang2023nfisac}, and the spatial non-stationarity of such apertures enables subarray-level coordination~\cite{ayub2026vrnet}. An atomic aperture lacks near-field focusing, because each vapor cell yields a single optical output and a decimeter-scale aperture is read by $M$ photodetectors instead of hundreds of radio-frequency chains. Digital processing of the $M$ outputs cannot restore the wavefront curvature averaged out within each cell.

This paper shows that such an aperture can nevertheless focus in the near field. Each atom contributes to the beat note with a weight set by the local LO field. The LO profile is therefore a continuous pre-detection beamformer, which a reconfigurable intelligent surface (RIS)~\cite{wu2020irs} illuminated by a single feed can synthesize. Recent works have studied spatial LO effects within a cell~\cite{cui2026theory,cui2026cqa} and cell-level LO control for far-field channels~\cite{peng2026cell}, placed RISs in the signal path of atomic receivers~\cite{peng2026ris,jeon2026isac}, and used focusing arrays to deliver LO power~\cite{yan2026nff}. None of these works employs the LO as a near-field focusing beamformer, synthesizes it with an RIS, or optimizes it for ISAC. Our contributions are as follows, with proofs omitted owing to space limitations.
\begin{itemize}
\item We derive an LO-defined signal model with finite optical depth and a mirror-source law that maps any focal point to RIS phases, with which the LO focuses within 0.05~dB of an ideal matched aperture.
\item We obtain a Fresnel-kernel closed form of the cell response, which shows that focusing requires matching the local angle and curvature in every cell and yields the depth of focus and a 6.2-dB planar-LO loss at 1.5~m.
\item We derive closed-form Cram\'er-Rao bounds (CRBs) for any cell length. Range is identifiable only with $M\ge3$ cells, per-cell readout costs 0.63~dB of range information for $M=6$, and the synthesized LO reduces the root range CRB 3.4-fold at 2~m versus a planar LO.
\item We minimize the position-error bound (PEB) under SINR constraints by an augmented Lagrangian method (ALM) with closed-form gradients. At a 15-dB SINR target, the optimized LO attains a PEB of 58.8~mm, compared with 257.7~mm for the best cell partition.
\end{itemize}

% =====================================================================
\section{System Model}
\label{sec:model}
% =====================================================================
\begin{figure}[!t]
\centering
\includegraphics[width=\columnwidth]{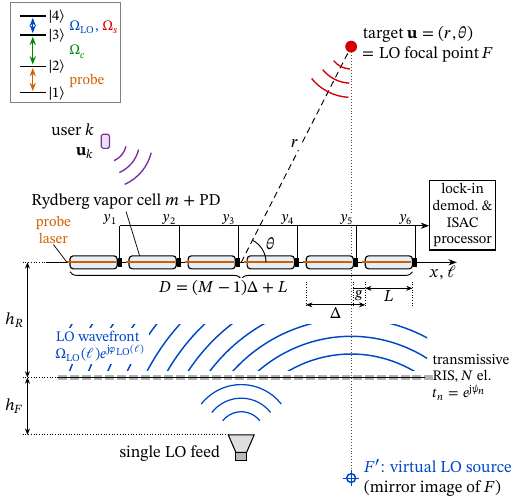}
\caption{System model. A single feed illuminates a transmissive RIS that synthesizes, across $M$ vapor cells read out by $M$ photodetectors, the LO wavefront of a virtual source $F'$ at the mirror image of the focal point $F$. The inset shows the four-level ladder.}
\label{fig:system}
\end{figure}

Consider an aperture on the $x$-axis with $M$ vapor cells of length $L$ and pitch $\Delta=L+g$, where $g$ is the inter-cell gap, as shown in Fig.~\ref{fig:system}. Cell $m$ occupies the segment $\Lm$ centered at $c_m=(m-\frac{M+1}{2})\Delta$, and the aperture length is $D=(M-1)\Delta+L$. A source at $\bu=(r,\theta)$ lies at distance $d(\ell;\bu)=\sqrt{r^2+\ell^2-2r\ell\cos\theta}$ from the aperture point $\ell$ and produces the normalized field
\begin{equation}
e(\ell;\bu)=\frac{r}{d(\ell;\bu)}\,e^{-\jj k(d(\ell;\bu)-r)},\qquad k=2\pi/\lambda .
\end{equation}

Each cell contains atoms in a four-level ladder driven by a probe laser with decay rate $\gamma_{21}$, a coupling laser with Rabi frequency $\Omega_c$, and the microwave transition with decay rates $\gamma_{31}$ and $\gamma_{41}$. The weak-probe absorption at microwave Rabi frequency $\Omega$ is~\cite{fleischhauer2005,gong2026raqr}
\begin{equation}
\alpha(\Omega)=\Big(\gamma_{21}+\frac{\Omega_c^2}{4\gamma_{31}+\Omega^2/\gamma_{41}}\Big)^{-1},
\end{equation}
the optical depth is $\OD(\Omega)=\OD_0\gamma_{21}\alpha(\Omega)$, the EIT slope is $\eta=\alpha'$, and the shot-noise-limited sensitivity $\eta e^{-\OD/2}$ peaks at $\eta^\star$. The LO and signal have the Rabi profiles $\Omega_{\LO}(\ell)e^{\jj\varphi_{\LO}(\ell)}$ and $\Omega_s(\ell)=s_0e(\ell;\bu)$ with $|\Omega_s|\ll\Omega_{\LO}$, and each cell is lock-in demodulated at the beat frequency.

\begin{proposition}[LO-defined beamformer]\label{prop:lo}
In the linear, quasi-static, thin-probe regime with shot-noise-limited readouts, the normalized output of cell $m$ is $y_m=\varsigma\,a_m(\bu;w)+n_m$ with $n_m\sim\CN(0,\sigma^2)$ i.i.d.\ and
\begin{equation}
a_m(\bu;w)=\frac1L\int_{\Lm}w(\ell)\,e(\ell;\bu)\,\dd\ell, \label{eq:model}
\end{equation}
where the LO-defined weight is
\begin{equation}
w(\ell)=\kappa_m\frac{\eta(\Omega_{\LO}(\ell))}{\eta^\star}e^{-\jj\varphi_{\LO}(\ell)}, \label{eq:weight}
\end{equation}
and $\kappa_m=\exp\!\big(-\frac{1}{2L}\int_{\Lm}\OD(\Omega_{\LO}(\ell))\,\dd\ell\big)$ accounts for probe absorption.
\end{proposition}

Proposition~\ref{prop:lo} implies that programming the LO programs an analog combiner that acts \emph{before} detection. Sampling each cell at $Q$ points gives $\ba(\bu)=\bB(\bu)\bw$, where $\bw\in\mathbb{C}^P$ with $P=MQ$ and $[\bB(\bu)]_{m,p}=\frac1Q e(\ell_p;\bu)\mathbb{1}\{\ell_p\in\Lm\}$. The phase of $w$ is the conjugate LO phase and is freely configurable, while its magnitude stays within $[0.9,1]$ whenever $\Omega_{\LO}$ lies in the EIT window $\{\Omega:\eta e^{-\OD/2}\ge0.9\,\eta^\star\}$, which spans 6.57~dB for the parameters of Section~\ref{sec:results} and is nearly independent of $\OD_0$. Within this window, $w$ is a phase-only continuous beamformer.

A feed at $(0,-h_R-h_F)$ illuminates a transmissive RIS of $N$ half-wavelength elements at $(x_n,-h_R)$ with coefficients $t_n=e^{\jj\psi_n}$, which produces the LO field $\bE_{\LO}=\bG\bt$ with
\begin{equation}
[\bG]_{p,n}=\frac{h_R\,e^{-\jj k\rho_{pn}}}{\rho_{pn}^2}\cdot\frac{h_F\,e^{-\jj k\rho_n^{\rm i}}}{(\rho_n^{\rm i})^2},
\end{equation}
where $\rho_{pn}$ and $\rho^{\rm i}_n$ are the element-to-sample and feed-to-element distances. Focusing at $\bu_F$ requires $\arg w(\ell)=k(d(\ell;\bu_F)-r_F)$, which means that the LO must appear to be radiated by the focal point itself. Lemma~\ref{lem:mirror} shows that a single feed achieves this when the RIS emulates a virtual source at the mirror image of the focal point.

\begin{lemma}[Mirror-source synthesis]\label{lem:mirror}
The RIS phases
\begin{equation}
\psi_n=k\rho^{\rm i}_n-s\,k\,\big\|(x_n,-h_R)-F'\big\|, \label{eq:mirror}
\end{equation}
with $F'=(r_F\cos\theta_F,-r_F\sin\theta_F)$ the mirror image of $F$ in the aperture line and $s=\operatorname{sign}(r_F\sin\theta_F-h_R)$, produce $\varphi_{\LO}(\ell)=-k\,d(\ell;\bu_F)+\text{const}$ to stationary-phase accuracy wherever the stationary RIS point lies on the RIS.
\end{lemma}

% =====================================================================
\section{Near-Field Focusing With an LO Beamformer}
\label{sec:focus}
% =====================================================================
We now show that a segmented aperture focuses in the near field only with an LO whose phase is spherical across the entire aperture. We compare the \emph{spherical} LO $w_F(\ell)=e^{\jj k(d(\ell;\bu_F)-r_F)}$, which is the target of Lemma~\ref{lem:mirror}, the \emph{planar} LO $w_{\rm pl}(\ell)=e^{-\jj k\ell\cos\theta_F}$ produced by a single far-field horn, and the \emph{fixed} LO $w\equiv1$ combined with digital beamforming. Let $d_m=d(c_m;\bu)$, let $\vartheta_m$ be the angle under which cell $m$ sees $\bu$, and define the Fresnel kernel
\begin{equation}
K(\zeta,\delta)=\frac12\int_{-1}^{1}e^{\jj(\zeta x-\delta x^2)}\dd x , \label{eq:kernel}
\end{equation}
which has a closed form in the Fresnel integrals $C(\cdot)$ and $S(\cdot)$ and satisfies $K(\zeta,0)=\sinc(\zeta/\pi)$ with $\sinc(x)=\sin(\pi x)/(\pi x)$.

\begin{theorem}[Fresnel-kernel cell response]\label{thm:fresnel}
To second order in the intra-cell coordinate, the response of cell $m$ to a spherical LO focused at $\bu_F$ is
\begin{equation}
\begin{aligned}
\tilde a_m&=\frac{r}{d_m(\bu)}\,e^{\jj\Phi_m}K(\zeta_m,\delta_m),\\
\Phi_m&=-k\big(d_m(\bu)-r\big)+k\big(d_m(\bu_F)-r_F\big),\\
\zeta_m&=\tfrac{kL}{2}\big(\cos\vartheta_m(\bu)-\cos\vartheta_m(\bu_F)\big),\\
\delta_m&=\tfrac{kL^2}{8}\Big(\frac{\sin^2\vartheta_m(\bu)}{d_m(\bu)}-\frac{\sin^2\vartheta_m(\bu_F)}{d_m(\bu_F)}\Big).
\end{aligned}
\end{equation}
The error obeys $|a_m-\tilde a_m|\le\frac{r}{\underline{d}}\big(\frac{kL^3}{96\sqrt3}(\underline{d}^{-2}+\underline{d}_F^{-2})+\frac{L}{4\underline{d}}\big)$, with $\underline{d}$ and $\underline{d}_F$ the minimum distances from cell $m$ to $\bu$ and $\bu_F$.
\end{theorem}

Theorem~\ref{thm:fresnel} separates the inter-cell phase $\Phi_m$, which is all that digital processing can exploit, from the local-angle mismatch $\zeta_m$ and the local-curvature mismatch $\delta_m$. These mismatches set the coherent cell gain $K$, which is lost before detection. Focusing therefore requires $\zeta_m\approx0$ and $\delta_m\approx0$ \emph{in every cell}, which only an LO with a spherical phase across the entire aperture achieves.

\begin{corollary}[Depth of focus]\label{cor:dof}
Along the focal ray, the power gain of the spherical LO is $G=|C(\beta)+\jj S(\beta)|^2/\beta^2$ with $\beta^2=D^2\sin^2\theta|r^{-1}-r_F^{-1}|/(2\lambda)$. The 3-dB region is $|r^{-1}-r_F^{-1}|\le r_{\rm DF}^{-1}$, where
\begin{equation}
r_{\rm DF}=\frac{\sin^2\theta}{4\beta_3^2}\,\frac{2D^2}{\lambda}\approx0.144\sin^2\theta\,\frac{2D^2}{\lambda},\qquad \beta_3=1.318 .
\end{equation}
Range focusing is therefore possible only for $r_F<r_{\rm DF}$.
\end{corollary}

\begin{proposition}[Planar-LO defocusing]\label{prop:planar}
For a source on the steering ray of a planar LO, $|a_m|\approx|\sinc(Lc_m\sin^2\theta_F/(\lambda r))|$. The outermost cells lose more than 3~dB for $r<r_{\LO}$, where
\begin{equation}
r_{\LO}=\frac{\pi}{x_3}\,\frac{L(M-1)\Delta\sin^2\theta_F}{2\lambda},\qquad x_3=1.392 .
\end{equation}
This loss occurs before detection and cannot be recovered by any subsequent processing.
\end{proposition}

The cell factor also suppresses the grating lobes of the sparse cell array to $|\sinc(L/\Delta)|$, or $-14.4$~dB for $L/\Delta=5/6$, whereas the fixed LO does not.

% =====================================================================
\section{Range-Angle Sensing Limits}
\label{sec:sensing}
% =====================================================================
With $N_s$ snapshots and an unknown source gain, the integrated SNR is $\gamma=N_s|\varsigma|^2/\sigma^2$ and the Fisher information matrix (FIM) of $\bu$ is $\bJ=2\gamma\Re\{\bD^\Hm\bP_{\ba}^\perp\bD\}$ with $\bD=[\partial_\theta\ba,\partial_r\ba]$ and $\bP_{\ba}^\perp=\bI-\ba\ba^\Hm/\|\ba\|^2$~\cite{stoica1990}. Writing $a_m=\rho_me^{\jj\phi_m}$, the FIM splits \emph{exactly} into a phase term, the $\rho_m^2$-weighted covariance of $\nabla\phi_m$, and an amplitude term driven by $\nabla\rho_m$. For a matched LO, the amplitude term is below $1.4\times10^{-6}$ of $\tr\bJ$ here.

\begin{theorem}[Closed-form CRBs]\label{thm:crb}
For a matched LO and second-order expansions, let $\sigma_c^2=\Var(c)=\Delta^2(M^2-1)/12$ and $\sigma_{c^2}^2=\Var(c^2)=\Delta^4(M^2-1)(M^2-4)/180$. Then, for any cell length $L\le\Delta$,
\begin{align}
\CRB_\theta&=\frac{1}{2\gamma Mk^2\sin^2\theta\,\sigma_c^2}, \label{eq:crbt}\\
\CRB_r&=\frac{2r^4}{\gamma Mk^2\sin^4\theta}\Big(\frac{1}{\sigma_{c^2}^2}+\frac{\cos^2\theta}{r^2\sigma_c^2}\Big). \label{eq:crbr}
\end{align}
\end{theorem}

In the proof, $\delta_m$ shifts the effective squared position of every cell from $c_m^2$ to $c_m^2+L^2/12$. The projector $\bP_{\ba}^\perp$ annihilates this common shift, and the cell length cancels.

\begin{corollary}[Identifiability and readout efficiency]\label{cor:crb}
Under the conditions of Theorem~\ref{thm:crb}: (i)~$\sigma_{c^2}^2=0$ for $M\le2$, and range is identifiable only with $M\ge3$ cells. (ii)~For $r\gg\sigma_{c^2}|\cos\theta|/\sigma_c$, $\sqrt{\CRB_r}\propto r^2$, and $\CRB_r\propto r^4/(MD^4)$ for large $M$. (iii)~Relative to an ideal fully digital aperture of length $M\Delta$ with the same total SNR, the segmented aperture retains the fraction $\xi_\theta=1-1/M^2$ of the angle information and $\xi_r=(1-1/M^2)(1-4/M^2)$ of the curvature information.
\end{corollary}

For $M=6$, reducing each $9.3\lambda$-long cell to a single optical output costs only $10\log_{10}(1/\xi_r)=0.63$~dB of range information when the LO is matched.

% Placed here so that LaTeX floats it to the top of the page on which Section VI begins.
\begin{figure*}[!t]
\centering
\includegraphics[width=\textwidth]{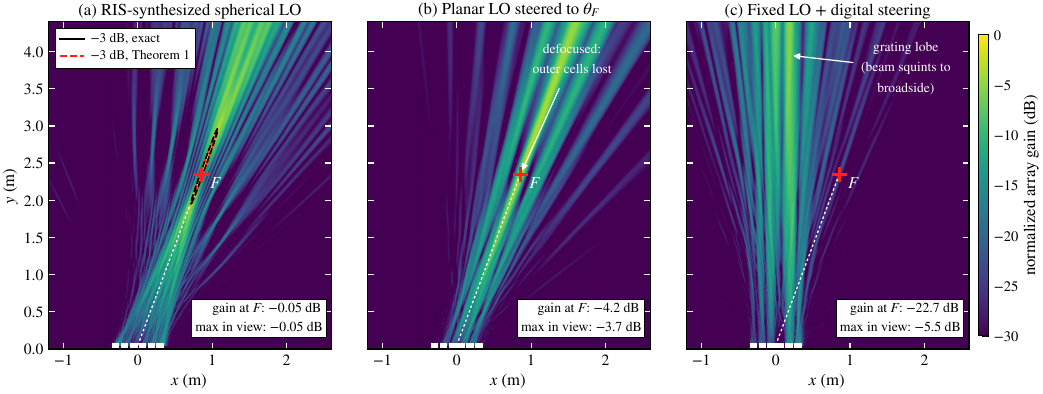}
\caption{Normalized array gain $|\ba(\bu_F)^\Hm\ba(\bu)|^2/(M\|\ba(\bu_F)\|^2)$ for an LO configured for $F=(2.5~\text{m},70^\circ)$. (a)~RIS-synthesized spherical LO with the exact and Theorem~\ref{thm:fresnel} $-3$-dB contours. (b)~Planar LO steered to $70^\circ$. (c)~Fixed LO with digital matched combining.}
\label{fig:beam}
\end{figure*}

A two-stage estimator approaches these bounds in practice. Direct maximization of the concentrated maximum-likelihood (ML) metric $T(\bu)=|\ba(\bu)^\Hm\by|^2/\|\ba(\bu)\|^2$ is unreliable, because the cell array has grating lobes every $\lambda/\Delta$ in $\cos\theta$ and the LO focus must lie close to the unknown source. The reconfigurable LO resolves both issues. Stage~1 sweeps the RIS-synthesized LO over $S$ sectors of half-width $0.95\lambda/(2\Delta)$ in $\cos\theta$ with one snapshot each and selects the sector and grid point with the largest metric. Stage~2 refocuses the LO at this estimate, acquires $N_2$ snapshots, and maximizes $T(\bu)$ locally.

% =====================================================================
\section{ISAC Design of the LO Wavefront}
\label{sec:isac}
% =====================================================================
The aperture receives a target echo and the uplink signals of $K$ users through the \emph{same} LO weight, $\by=\varsigma_T\ba_Tx_T+\sum_k\varsigma_k\ba_kd_k+\bn$, where $\ba_i=\bB(\bu_i)\bw$ and $\gamma_T$ and $\gamma_k$ are the per-cell SNRs. Treating the users as Gaussian interference, let $\bR_T=\bI+\sum_k\gamma_k\ba_k\ba_k^\Hm$, $\tA=[\ba_T,\partial_\theta\ba_T,\partial_r\ba_T]$, and $\bF=\tA^\Hm\bR_T^{-1}\tA$. The target FIM is the Schur complement $\bJ_T=2\gamma_T\Re\{\bF_{22}-\bF_{21}F_{11}^{-1}\bF_{12}\}$, and $\PEB=\sqrt{\tr(\bT\bJ_T^{-1})}$ with $\bT=\diag(r_T^2,1)$. With minimum mean-square-error (MMSE) combining, $\SINR_k=\gamma_k\ba_k^\Hm\bR_k^{-1}\ba_k$ with $\bR_k=\bI+\gamma_T\ba_T\ba_T^\Hm+\sum_{j\ne k}\gamma_j\ba_j\ba_j^\Hm$. Since the weight is phase-only within the EIT window, we optimize $\bphi\in[0,2\pi)^P$ in
\begin{equation}
(\mathrm{P1}):\ \min_{\bphi}\ \log\PEB(e^{\jj\bphi})\ \ \text{s.t.}\ \ \SINR_k(e^{\jj\bphi})\ge\Gamma_k,\ \forall k. \label{eq:P1}
\end{equation}

\begin{proposition}[Gradients]\label{prop:grad}
Let $\bh=F_{11}^{-1}\bF_{12}$, $\bE=[-\bh^\T,\bI_2]^\T$, $\bH=-\bE\bJ_T^{-1}\bT\bJ_T^{-1}\bE^\Hm$, $[\bz_0,\bz_\theta,\bz_r]=\bR_T^{-1}\tA\bH$, $\bv_k=\bR_T^{-1}\tA\bH\tA^\Hm\bR_T^{-1}\ba_k$, and $\bq_k=\bR_k^{-1}\ba_k$, with $\bB_0$, $\bB_\theta$, and $\bB_r$ built from $e$, $\partial_\theta e$, and $\partial_r e$ at $\bu_T$. Then
\begin{equation}
\tfrac{\partial\PEB^2}{\partial\phi_p}=-4\gamma_T\Im\{w_pg_p^*\},\quad \tfrac{\partial\SINR_k}{\partial\phi_p}=-2\Im\{w_ps_{k,p}^*\},
\end{equation}
with
\begin{align}
\bg&=\textstyle\sum_{i\in\{0,\theta,r\}}\bB_i^\Hm\bz_i-\sum_k\gamma_k\bB_k^\Hm\bv_k,\notag\\
\bs_k&=\gamma_k\Big[\bB_k^\Hm\bq_k-\textstyle\sum_{i\ne k}\gamma_i(\ba_i^\Hm\bq_k)^*\bB_i^\Hm\bq_k\Big],\notag
\end{align}
where $\bB_k=\bB(\bu_k)$ and the last sum includes the target. All gradients cost $\mathcal{O}((K+3)P+KM^3)$.
\end{proposition}

We solve (P1) by a safeguarded ALM~\cite{birgin2014}. With $c_k=1-\SINR_k/\Gamma_k$ and multipliers $\nu_k\ge0$, each outer iteration minimizes $\mathcal{L}_\varrho=\log\PEB+\frac{1}{2\varrho}\sum_k(\max\{0,\nu_k+\varrho c_k\}^2-\nu_k^2)$ by L-BFGS with the gradients of Proposition~\ref{prop:grad}. It then updates $\nu_k\leftarrow\min\{\bar\nu,\max\{0,\nu_k+\varrho c_k\}\}$ and multiplies $\varrho$ by 4 whenever the infeasibility-complementarity measure is not halved. Every feasible limit point that satisfies the constant positive linear dependence condition is a Karush-Kuhn-Tucker point of (P1)~\cite{birgin2014}. The RIS realizes $\bphi^\star$ by solving $\min_{\bt,\alpha}\|\alpha\bG\bt-\bb\|^2$ over unit-modulus $\bt$ with $\bb=e^{-\jj\bphi^\star}$ by majorization-minimization~\cite{sun2017mm}, which alternates $\alpha=(\bG\bt)^\Hm\bb/\|\bG\bt\|^2$ and $\bt\leftarrow\exp(\jj\arg[(\mu\bI-\bG^\Hm\bG)\bt+\bG^\Hm\bb/\alpha])$, where $\mu$ is the largest eigenvalue of $\bG^\Hm\bG$.

% =====================================================================
\section{Numerical Results}
\label{sec:results}
% =====================================================================
At $f_c=28$~GHz, where $\lambda=10.71$~mm, the aperture has $M=6$ cells of length $L=0.10$~m, equal to $9.3\lambda$, and gaps $g=0.02$~m, which gives $D=0.70$~m and $2D^2/\lambda=91.5$~m. A half-wavelength array of the same length would need 131 radio-frequency chains, whereas the proposed aperture uses six photodetectors. The EIT parameters are $\gamma_{21}=2.6$, $\gamma_{31}=\gamma_{41}=0.15$, and $\Omega_c=4$ in units of $2\pi\cdot$MHz, with $\OD_0=1$. The RIS has $N=243$ elements over $W_R=1.30$~m with $h_R=0.2$~m and $h_F=0.7$~m, and $Q=48$. To validate the analysis, all responses use exact integration of~\eqref{eq:model}, and the RIS-synthesized LO is the field generated by~\eqref{eq:mirror} and mapped through the full EIT model~\eqref{eq:weight}, without the approximations of Sections~\ref{sec:focus} and~\ref{sec:sensing}.

\begin{figure*}[!p]
\centering
\begin{minipage}[t]{\columnwidth}
\centering
\includegraphics[width=\columnwidth]{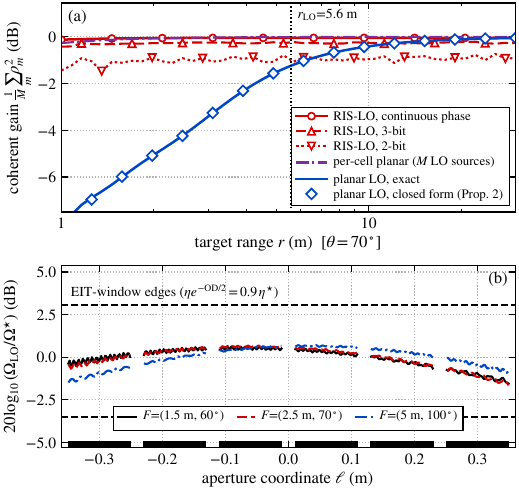}
\caption{(a)~Coherent cell gain $\frac1M\sum_m\rho_m^2$ for a source at the focal point with $\theta=70^\circ$, for the RIS-synthesized LO with continuous, 3-bit, and 2-bit phases, $M$ per-cell planar LOs, and a single planar LO. (b)~Synthesized LO Rabi frequency across the aperture for three focal points.}
\label{fig:mismatch}
\end{minipage}\hfill
\begin{minipage}[t]{\columnwidth}
\centering
\includegraphics[width=\columnwidth]{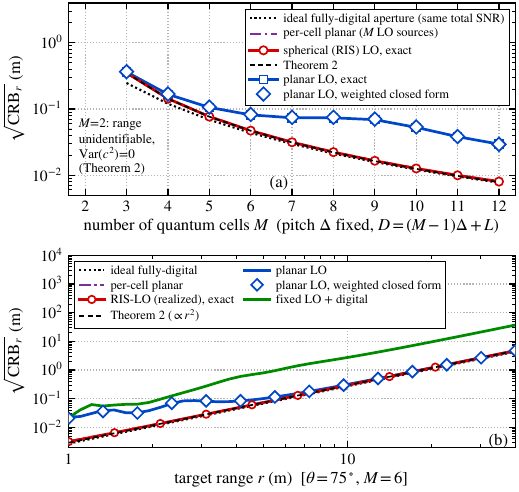}
\caption{Root range CRB at $\gamma=20$~dB versus (a)~$M$ for $\bu=(4~\text{m},75^\circ)$ and (b)~range for $M=6$ and $\theta=75^\circ$. The ideal digital aperture has length $M\Delta$ and total SNR $M\gamma$, and the diamonds show Theorem~\ref{thm:crb} with variances weighted by the planar-LO cell gains $\rho_m^2$.}
\label{fig:scaling}
\end{minipage}
\end{figure*}

\begin{figure*}[!p]
\centering
\begin{minipage}[t]{\columnwidth}
\centering
\includegraphics[width=\columnwidth]{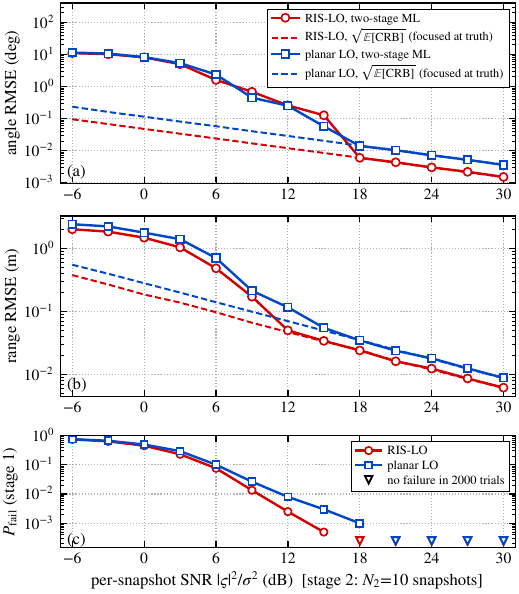}
\caption{Two-stage localization with $S=6$ and $N_2=10$ over 2000 trials per point, with targets uniform in $\cos\theta$ and $r$ over $[55^\circ,85^\circ]\times[1.5,6]$~m. (a)~Angle and (b)~range RMSE. (c)~Stage-1 failure probability.}
\label{fig:estimation}
\end{minipage}\hfill
\begin{minipage}[t]{\columnwidth}
\centering
\includegraphics[width=\columnwidth]{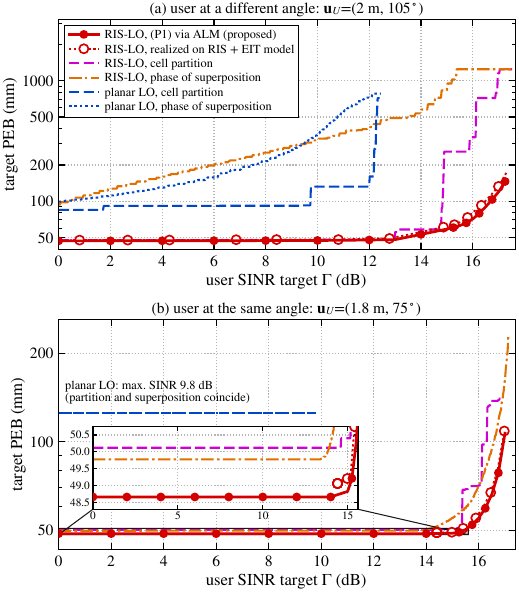}
\caption{Target PEB versus user SINR target $\Gamma$ for a target at $(4~\text{m},75^\circ)$ and one user at $\bu_U$, with per-cell SNRs $\gamma_T=20$~dB and $\gamma_U=10$~dB. The baselines are the best of all $2^M$ cell partitions between two LOs and the best phase-of-superposition profile. The inset in (b) magnifies the overlapping curves.}
\label{fig:isac}
\end{minipage}
\end{figure*}

\subsection{Near-Field Focusing}
The RIS-synthesized LO focuses almost ideally, whereas both baselines lose most of the near-field gain. In Fig.~\ref{fig:beam}(a), its focal spot is confined in angle and range around $F$, with a gain of $-0.05$~dB relative to an ideal matched aperture. The synthesized phase deviates from the spherical profile by $0.35^\circ$ rms, and the 2.3-dB amplitude ripple stays inside the EIT window, which guarantees $|w|\ge0.967$. The $-3$-dB contour of Theorem~\ref{thm:fresnel} is indistinguishable from the exact one. The planar LO in Fig.~\ref{fig:beam}(b) yields a beam elongated in range with only $-4.2$~dB at $F$, because the outer cells are defocused as predicted by Proposition~\ref{prop:planar}. The fixed LO in Fig.~\ref{fig:beam}(c) attains $-22.7$~dB at $F$, and its strongest response is a grating lobe near broadside. In Fig.~\ref{fig:mismatch}(a), Proposition~\ref{prop:planar} predicts the planar-LO loss of 6.2, 4.2, and 1.5~dB at 1.5, 2.5, and 5~m, with $r_{\LO}=5.6$~m. The synthesized LO stays within 0.12~dB of the ideal from 1 to 30~m and loses 0.25 and 0.92~dB with 3-bit and 2-bit phases at 2.5~m, while its amplitude stays inside the EIT window in Fig.~\ref{fig:mismatch}(b).

\subsection{Sensing Limits and Localization}
Range-angle focusing translates directly into localization accuracy. Fig.~\ref{fig:scaling}(a) validates Theorem~\ref{thm:crb} and Corollary~\ref{cor:crb}. The closed form overlays the exact CRB, range is unidentifiable for $M=2$, and for $M=6$ the root-CRB gap to the ideal digital aperture is 1.081, close to the predicted $1/\sqrt{\xi_r}=1.076$. In Fig.~\ref{fig:scaling}(b), the RIS-synthesized LO follows the $r^2$ law with $\sqrt{\CRB_r}=12.1$, 47.5, and 296.0~mm at 2, 4, and 10~m, within 0.8\% of the ideal spherical LO. The planar LO is worse by factors of 3.43, 1.72, and 1.07, a penalty that vanishes only outside the effective near field, and the fixed LO is 7 to 12 times worse. For $r\ge1.5$~m, Theorem~\ref{thm:crb} is within 3.5\% of the exact root range CRB.

With 16 snapshots per fix, the two-stage estimator in Fig.~\ref{fig:estimation} attains the range bound from an SNR of 12~dB, where the RMSE exceeds the bound by 6\%, and the angle bound from 18~dB. Its stage-1 failure probability is at most $5\times10^{-4}$ from 15~dB onward, and below 15~dB occasional grating-lobe selections cause angle errors of about $5.5^\circ$. The planar LO reaches its higher range bound only from about 18~dB and fails two to six times more often in stage~1 between 9 and 15~dB. At high SNR, the synthesized LO reduces the RMSE 2.4-fold in angle and 1.4-fold in range.

\subsection{ISAC Trade-Off}
The optimized LO sustains near-optimal sensing up to high SINR targets, whereas cell partitioning fails. In Fig.~\ref{fig:isac}(a), where the user and target lie at different angles, the PEB rises only from 47.0~mm at $\Gamma=0$~dB to 48.1~mm at 13~dB and reaches 58.8~mm at 15~dB, with a maximum SINR of 17.5~dB. The best cell partition deteriorates beyond 13~dB to 257.7~mm at 15~dB, which is 4.4 times worse, because entire cells must serve the user, whereas the optimized LO lets every cell serve both directions partially. A planar LO cannot exceed an SINR of 12.5~dB. In Fig.~\ref{fig:isac}(b), the user shares the target angle and can be separated only in range. The optimized PEB stays between 48.7 and 48.8~mm up to 15~dB, while a planar LO cannot reach an SINR of 10~dB. Range focusing by the LO thus provides a new degree of freedom for spatial multiplexing. The realized LO stays within 3.7\% of the optimal PEB with an SINR shortfall of at most 0.81~dB for $\Gamma\le16$~dB, and one ALM run takes 0.62~s on one CPU core.

% =====================================================================
\section{Conclusion}
% =====================================================================
The LO of a Rydberg superheterodyne receiver is a continuous pre-detection beamformer. Synthesized by a passive RIS, it lets a segmented quantum aperture with few optical readouts focus in range and angle like an XL-MIMO array. Range is identifiable with three or more cells, per-cell readout retains the fraction $(1-1/M^2)(1-4/M^2)$ of the range information, and the optimized LO reduces the position error 4.4-fold versus the best cell partition. Wideband operation and experimental validation remain future work.

\section*{Acknowledgment}
This work was supported by the xGMobile Project (XGM-AFCCT-2026-8-27-1) with resources from EMBRAPII/MCTI (Grant 052/2023 PPI IoT/Manufatura 4.0), CNPq (302085/2025-4 and 306199/2025-4), FAPEMIG (APQ-05305-23, PPE-00124-23, and RED-00194-23), FINEP (No.~1060/2, Contract 01.25.0883.00), and RNP, with resources from MCTIC (Grant No.~01245.020548/2021-07), under the Brazil 6G Project of the Radiocommunication Reference Center of Inatel, Brazil. The authors also acknowledge the support of ABRINT, MODIRUM/GESPI, and NIC.br.

\bibliographystyle{IEEEtran}
\bibliography{references}

\end{document}